\documentclass[a4paper, 11pt]{article}
\usepackage[normalem]{ulem}
\usepackage{titlesec}
\usepackage{comment}
\usepackage[english]{babel}
\usepackage[T1]{fontenc}
\usepackage{amssymb}
\usepackage{amsthm}
\usepackage[a4paper,top=2.5cm,bottom=2.5cm,left=2cm,right=2cm,marginparwidth=1.75cm]{geometry}
\usepackage{enumerate}
\usepackage{wrapfig}
\usepackage{enumerate}
\usepackage{enumitem}

\usepackage[dvipsnames]{xcolor}
\usepackage[dvipsnames]{xcolor}

\newcommand{\lJ}[1]{\lambda_{#1}}
\newcommand{\lT}[1]{\tilde{\lambda}_{#1}}

\newcommand{\Ji}{\mathrm{Ji}}
\newcommand{\Jf}{\mathrm{Jf}}

\newcommand{\diag}{\operatorname{diag}}

\usepackage[export]{adjustbox}
\usepackage{subfig}
\usepackage{amsmath}
\usepackage{graphicx}
\usepackage[colorinlistoftodos]{todonotes}
\usepackage[colorlinks=true, allcolors=blue,hypertexnames=false]{hyperref}
\usepackage{float}

\usepackage{amsmath,amsfonts,amssymb,amsthm}
\usepackage{mathtools}
\usepackage{array}
\usepackage{commath}

\title{Improving early warning in network dynamics by adding designed dynamical noise}
\author{%
Esteban Vargas {Bernal}{$^{1}$}, Naoki Masuda{$^{2,3,4}$} \\[1.5ex]
\begin{minipage}{0.92\textwidth}\centering\normalsize
{$^{1}$Universidad del Rosario, Matem\'aticas Aplicadas y Ciencias de la Computaci\'on, Bogot\'a, Colombia\\
$^{2}$Gilbert S. Omenn Department of Computational Medicine and Bioinformatics,\\ University of Michigan, Ann Arbor, MI, USA\\
$^{3}$Department of Mathematics, University of Michigan, Ann Arbor, MI, USA\\
$^{4}$Center for Computational Social Science, Kobe University, Kobe, Japan}
\end{minipage}}

\newtheorem{definition}{Definition}
\newtheorem{proposition}{Proposition}
\newtheorem*{proposition*}{Proposition}

\newtheorem{remark*}{Remark}

\usepackage{algorithmic}
\usepackage{algorithm}

\titleformat{\paragraph}
{\normalfont\normalsize\bfseries}{\theparagraph}{1em}{}
\titlespacing*{\paragraph}
{0pt}{3.25ex plus 1ex minus .2ex}{1.5ex plus .2ex}

\newcounter{savealgorithm}

\RequirePackage[normalem]{ulem}
\RequirePackage{color}\definecolor{RED}{rgb}{1,0,0}\definecolor{BLUE}{rgb}{0,0,1}
\RequirePackage{settobox}
\RequirePackage{letltxmacro}

\begin{document}
\maketitle

\begin{abstract}

Early warning signals based on critical slowing down can help anticipate tipping points in networked dynamical systems. Averaging variance-based signals over nodes can improve their reliability, but correlations between nodes limit the reduction of fluctuations achieved by averaging. We propose to overcome this limitation by injecting designed dynamical noise into the system. Although additional dynamical noise increases uninformative fluctuations in individual node states, it can reduce correlations between them and may thus make the averaged signal a more reliable early warning signal for impending tipping points. Using a linearized description of the stochastic dynamics, we develop two noise-injection methods: one that requires the system's Jacobian and an approximation that requires only the intensity of the common noise acting on the nodes. We establish conditions under which the Jacobian-informed method produces a diagonal stationary covariance matrix and minimizes a normalized random fluctuation of the averaged variance signal at the design point. Numerical simulations show that both methods reduce relative fluctuations in the signal and improve its monotonic increase toward a tipping point. The Jacobian-free method achieves comparable performance while injecting less noise. These results demonstrate that appropriately structured dynamical noise can improve, rather than degrade, early warning signals in dynamics on networks.

\end{abstract}

\section{Introduction}\label{sec:intro}

A tipping point is a sharp change in the state of a system caused by a gradual change of a parameter \cite{scheffer2009critical, scheffer2012anticipating}. Because the resulting change is often irreversible or hard to reverse \cite{scheffer2012anticipating}, anticipating tipping points is a critical question in many fields, with examples ranging from extinction events in ecology \cite{hughes1994catastrophes, scheffer2009critical} to desertification in climate dynamics \cite{demenocal2000abrupt}. Metrics designed to anticipate tipping points are called early warning signals (EWSs). Many EWSs exploit critical slowing down (CSD), that is, the progressively lower rate of return to the equilibrium as the system approaches a bifurcation, which inflates the variance and the autocorrelation of the state; the variance and autocorrelation are representative CSD-based EWSs \cite{scheffer2009early, scheffer2012anticipating, dakos2015resilience}. For low-dimensional  systems, CSD has led to mathematical foundations, including a classification of the mechanisms that produce tipping and variance scaling laws as the bifurcation is approached \cite{kuehn2011mathematical, ashwin2012tipping, kuehn2013mathematical}. More recently, machine learning approaches to build EWSs have been considered for scenarios in which large amount of training data is available \cite{bury2021deep, deb2022machine, liu2024early}.

CSD also occurs in networked dynamical systems, where the leading eigenvalue of the Jacobian of the deterministic dynamics governs the slowest rate of return to equilibrium and approaches zero as the system approaches a bifurcation. For example, a mutualistic community modeled as a network of interacting species shows CSD before it collapses \cite{lever2020foreseeing}. A power grid can show CSD, with increasing voltage variance before voltage collapse \cite{ghanavati2014understanding}. One can exploit CSD to construct EWSs for networks, with the additional opportunity to combine time-series observations from multiple nodes. Existing approaches include dynamical network biomarkers that anticipate sudden progression of complex diseases \cite{chen2012detecting}, methods based on network control theory \cite{aparicio2021structure}, heuristic methods based on node ranking \cite{maclaren2023early}, stochastic differential-equation approaches that account for uncertainty in EWSs \cite{masuda2024anticipating, yu2026using}, methods that estimate the Jacobian or its leading eigenvalue \cite{grziwotz2023anticipating, garain2025early}, and machine-learning-based methods \cite{liu2024early, panahi2024machine}.

One approach to constructing CSD-based EWSs for networked systems is to average single-node EWSs over multiple informative nodes \cite{patterson2021and, maclaren2023early, masuda2024anticipating, yu2026using}. Averaging can reduce fluctuations in the node-level signals through the central limit theorem, possibly improving the reliability of the network-level EWS. However, its effectiveness depends on correlations among the node-level EWSs: strongly correlated fluctuations limit the noise reduction achieved by combining signals from different nodes. Here, we propose to improve variance-based EWSs by injecting designed dynamical noise in addition to the noise inherent in the system. The injected noise aims to decorrelate fluctuations in the node states and therefore make averaging their sample variances more effective. This approach entails a potential trade-off because additional noise may also obscure the signatures of CSD or induce premature tipping. Using a linearized description of the stochastic dynamics, we develop two noise-injection methods: a Jacobian-informed method that uses the system's Jacobian and a Jacobian-free approximation that requires only the intensity of the common noise acting on the nodes. 
We establish conditions under which the Jacobian-informed injection eliminates correlations between node states and minimizes the coefficient of variation of the EWS constructed by averaging the sample variances over all nodes at the design point. Numerical simulations on model and empirical networks show that both methods reduce relative fluctuations in the EWS and improve its monotonic increase toward the tipping point, with the Jacobian-free method achieving comparable performance while injecting less noise.

\section{Theory of noise design} \label{sec:theory}

\begin{figure}[t]
\centering
\includegraphics[width=\textwidth]{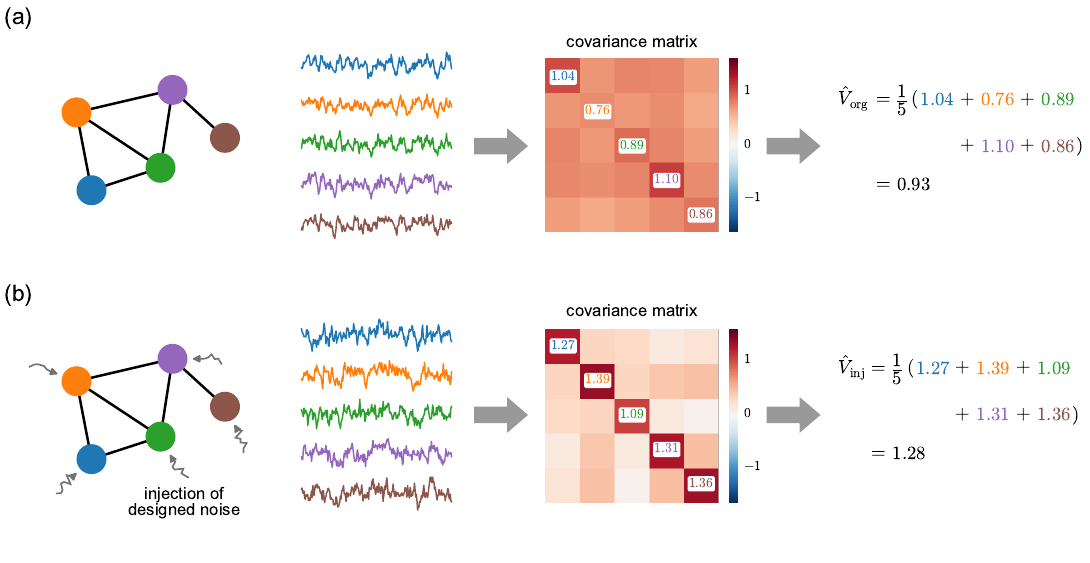}
\caption{Schematic of the variance-based EWS without and with noise injection. (a) Original dynamical system. Each of the $N=5$ nodes has a state, $X_i$, that obeys stochastic dynamics driven by external noise. From the observed nodal time series, we compute the sample covariance matrix, whose diagonal entries are the sample variances of the individual nodes. The EWS considered in this article, $\hat{V}_{\rm org}$, is the average of these five sample variances. Common noise or interactions between nodes may induce strong correlations between their states, resulting in sizable off-diagonal entries of the covariance matrix. (b) Dynamical system with designed noise injection. The injected noise increases fluctuations in the nodal time series and their sample variances, making the EWS, $\hat{V}_{\rm inj}$, larger than $\hat{V}_{\rm org}$. At the same time, the designed noise also intends to suppress correlations between nodes, making the off-diagonal entries of the covariance matrix close to zero. The time series and numerical values are for illustration only.}
\label{fig:schem}
\end{figure}

In this section, we develop the theory and construction of designed dynamical noise that we inject into the nodes of a network. The purpose of noise injection is to make the covariance matrix of the node states as close as possible to a diagonal matrix. See Figure \ref{fig:schem} for a schematic. Figure \ref{fig:schem}(a) shows time series observed at each node, from which we compute the sample covariance matrix and a representative EWS. Injecting designed dynamical noise (Figure \ref{fig:schem}(b)) changes the observed nodal time series and their covariance matrix. Noise injection increases the variances of the node states because the time series become noisier than in the original system. However, our aim is to reduce correlations between nodes, making the covariance matrix closer to diagonal, without adding too much noise. With or without noise injection, we use the average of the sample variances over all nodes as the EWS, denoted by $\hat{V}_{\rm org}$ and $\hat{V}_{\rm inj}$ in Figure \ref{fig:schem} for the original dynamical system and the system with noise injection, respectively. We then show that, under carefully designed noise injection, this EWS can better anticipate tipping points than the same EWS computed for the original dynamical system.

\subsection{Model}

We study stochastic dynamics on undirected and potentially weighted networks in which each node $i$ of the network has a state $X_i$ whose dynamics is described by a stochastic differential equation of the form
\begin{align}
\label{eqn:general_SDE}
 \mathrm{d}X_i = \mu_i(t,\vec{X}) \mathrm{d}t + \left( B_e\mathrm{d}\vec{W} \right)_i \,,
\end{align}
where $\vec{X} = [X_1, \ldots, X_N]^\top$; $N$ is the number of nodes in the network; $^{\top}$ represents the transposition; $B_e$ is a matrix representing the structure of the external dynamical noise; $\vec{W}$ is a vector of independent Wiener processes and represents the sources of external dynamical noise. Function $\mu_i$ depends on
the intrinsic dynamics of the $i$th node and the interactions between the $i$th node and other nodes.
Function $\mu_i$ also depends on a bifurcation parameter, which we do not write explicitly, that gradually changes toward a tipping (i.e., bifurcation) point. We assume that the external noise is composed of an independent component of intensity $s$ at each node and a common component of intensity $s_{\textnormal{c}}$ that is shared by all nodes, so that $B_e$ is a $N\times (N+1)$ matrix given by $B_e = \left[\, sI \;\; s_{\textnormal{c}}\vec{1} \,\right]$, where $I$ is the identity matrix, and
$\vec{1} = [1,\ldots,1]^\top$. We therefore obtain $B_eB_e^\top = s^2 I + s_{\textnormal{c}}^2\vec{1}\vec{1}^\top$. The common component models an environmental noise source that perturbs all nodes simultaneously. 

As the dynamical system approaches a tipping point, CSD occurs, where the speed at which $\vec{X}$ returns to an equilibrium in response to a random perturbation decreases \cite{scheffer2009early, scheffer2012anticipating, dakos2015resilience}. CSD induces a large variance of $X_i$ such that the sample variance of $X_i$ from the observed time series, or its average over nodes, can be used as an EWS anticipating a tipping point.

\subsection{Jacobian-informed noise injection} \label{sec:exact_injection}

With the aim of improving EWSs, we add dynamical noise with $N$ independent noise sources through an $N\times N$ mixing matrix, $\Delta B$, to the original dynamical system given by \eqref{eqn:general_SDE} (see Figure~\ref{fig:schem}(b)). We write the altered stochastic dynamics by
\begin{align} \label{eqn:system_no_yes_injection}
 \mathrm{d}X_i & = \mu_i(t,\vec{X}) \mathrm{d}t + \left(B_e \mathrm{d}\vec{W}\right)_i + \left(\Delta B \mathrm{d}\vec{W}' \right)_i \,,
\end{align}
where $\vec{W}'$ is an $N$-dimensional vector of independent Wiener processes that are independent of $\vec{W}$.
We call \eqref{eqn:system_no_yes_injection} the system with noise injection.
We design matrix $\Delta B$ to make EWSs better.

Let $J$ be the Jacobian of the deterministic part of the original system,
evaluated at $\vec{X}^* = [X_1^*, \ldots, X_N^*]^\top$. The linearizations of \eqref{eqn:general_SDE} and \eqref{eqn:system_no_yes_injection} are the Ornstein-Uhlenbeck (OU) processes
\begin{align}\label{eqn:OU_org}
 \mathrm{d}\vec{Z} = J\vec{Z}\mathrm{d}t + B_e\mathrm{d}\vec{W}\,
\end{align}
and
\begin{align}\label{eqn:OU_inj}
 \mathrm{d}\vec{Z} = J\vec{Z}\mathrm{d}t + B_e \mathrm{d}\vec{W}+\Delta B\mathrm{d}\vec{W}'\, ,
\end{align}
respectively, where $\vec{Z} = \vec{X} - \vec{X}^*$.

We build $\Delta B$ to make the covariance matrix of the state, $\vec{X}$, with noise injection be close to diagonal. In this section, we assume to know the Jacobian $J$ of the original dynamical system at equilibrium and the external noise matrix $B_e$. Let $C_{\rm{org}}$ and $C_{\Ji}$ denote the covariance matrices in the equilibrium of the original system and the system with noise injection, respectively, with linear $\mu_i$ (i.e., for \eqref{eqn:OU_org} and \eqref{eqn:OU_inj}).
\begin{proposition}\label{prop:lyapunov_inj}
 For the OU process given by \eqref{eqn:OU_inj}, we obtain
 \begin{align}
 -J C_{\Ji} - C_{\Ji} J^\top = B_eB_e^\top + \Delta B \Delta B^\top \, .
\label{eq:Delta-B}
 \end{align}
\end{proposition}
\noindent
See Appendix~\ref{sec:appendix_lyapunov} for the proof.
 
We now build a matrix $\Delta B$ that makes $C_{\Ji}$ a diagonal matrix. To this end, we use the following proposition:
\begin{proposition}[{p.\;136 of \cite{berman1994nonnegative}}] \label{prop:M_matrix}
If $\mathcal{H}$ is an invertible M-matrix,\footnote{A square matrix is an M-matrix if (i) its eigenvalues have nonnegative real part and (ii) its off-diagonal entries are less than or equal to zero.} then there exists a diagonal matrix $\mathcal{D}$ with positive diagonal entries such that $\mathcal{H}\mathcal{D}+\mathcal{D}\mathcal{H}^\top$ is positive definite.
\end{proposition}

We prove Proposition \ref{prop:M_matrix} in Appendix \ref{sec:proof_prop_M_matrix}, where we also give details on how to build matrix $\mathcal{D}$. Assume that $-J$ is an invertible M-matrix.
Then, by Proposition \ref{prop:M_matrix}, we can find a diagonal matrix $\tilde{C}_{\Ji}$ such that $-J \tilde{C}_{\Ji} - \tilde{C}_{\Ji} J^\top$ is positive definite. Therefore, we can write
\begin{equation}
-J \tilde{C}_{\Ji} - \tilde{C}_{\Ji} J^\top = B_0B_0^{\top}
\label{eq:def-B_0}
\end{equation}
using an $N\times N$ positive definite matrix $B_0$. Now we choose a sufficiently large $\beta$ $(>0)$ such that $\beta B_0 B_0^\top - B_eB_e^\top$ is positive definite. For example, for $B_eB_e^\top = s^2 I + s_{\textnormal{c}}^2\vec{1}\vec{1}^\top$, whose largest eigenvalue is $s^2 + s_{\textnormal{c}}^2 N$, we can set
\begin{align}\label{eqn:beta}
 \beta = \frac{s^2 + s_{\textnormal{c}}^2 N}{\lambda_{\min}( B_0B_0^\top )} + \epsilon \,,
\end{align}
where $\lambda_{\min}(\cdot)$ is the smallest eigenvalue of a symmetric matrix, and $\epsilon$ is any small positive scalar. Because $\beta B_0 B_0^\top - B_eB_e^\top$ is positive definite,
there exists a unique positive definite matrix $\Delta B$ satisfying
\begin{equation}
\Delta B \Delta B^\top = \beta B_0 B_0^\top - B_eB_e^\top
\label{eqn:exact_injection}
\end{equation}
(see Theorem 7.2.6 of \cite{horn2012matrix}).
We propose to inject dynamical noise to the original stochastic dynamical system using the mixing matrix $\Delta B$. We call this method the Jacobian-informed injection because it requires $J$.
The following proposition establishes that the covariance matrix $C_{\Ji}$ of the OU process (\ref{eqn:OU_inj}) is diagonal.

\begin{proposition}\label{prop:C_more_diagonal}
Let $J$ be a Jacobian in stationarity of the original system such that $-J$ is an invertible M-matrix. Let $\Delta B$ be given by \eqref{eqn:exact_injection}, where $\beta > 0$ makes $\beta B_0 B_0^\top - B_eB_e^\top$ positive definite, and $B_0$ is given by \eqref{eq:def-B_0} with a diagonal matrix $\tilde{C}_{\Ji}$. Let $C_{\Ji}$ be the covariance matrix in stationarity for the linearized OU system under the Jacobian-informed injection. Then, $C_{\Ji} = \beta \tilde{C}_{\Ji}$ and therefore is diagonal.
\end{proposition}

\begin{proof}
{Let $B_0$ be a matrix such that $-J \tilde{C}_{\Ji} - \tilde{C}_{\Ji} J^\top = B_0B_0^{\top}$, where $\tilde{C}_{\Ji}$ is a diagonal matrix. Let $\beta $ be a positive scalar such that $\beta B_0 B_0^\top - B_eB_e^\top$ is positive definite. Then,}
 \begin{align}
 -J C_{\Ji} - C_{\Ji} J^\top & = B_eB_e^\top + \Delta B \Delta B^\top \notag \\
 & = B_eB_e^\top + \beta B_0 B_0^\top - B_eB_e^\top \notag \\
 & = \beta \left( -J \tilde{C}_{\Ji} - \tilde{C}_{\Ji}J^\top \right) \notag \\
 & = -J \left( \beta \tilde{C}_{\Ji} \right) - \left( \beta \tilde{C}_{\Ji} \right) J^\top \, .
 \end{align}
Therefore, we conclude that $C_{\Ji} = \beta \tilde{C}_{\Ji}$.

Note that the Lyapunov equation $ -J C_{\Ji} - C_{\Ji} J^\top = B_eB_e^\top + \Delta B \Delta B^\top$ has a unique solution for $C_{\Ji}$. 
This is because we have that no pair of eigenvalues of $J$ adds up to zero, which is a sufficient condition for the uniqueness of the solution $C_{\Ji}$ (see Theorem 4.4.5 of \cite{horn1994topics}).

\end{proof}

As the bifurcation parameter approaches the bifurcation, the real part of at least one eigenvalue of $J$ approaches $0$ from the negative side. Therefore,
\eqref{eq:def-B_0} implies that the minimum eigenvalue of $B_0$ approaches 0 such that
$\beta$ diverges owing to \eqref{eqn:beta}. Because strong additive noise may obscure useful signals of the impending bifurcation or induce premature tipping, we compute $\beta$ and hence $\Delta B$ reasonably far from the bifurcation point and keep $\Delta B$ fixed as the system approaches the bifurcation. The covariance matrix $C_{\Ji}$ then need not remain exactly diagonal, but this approach avoids injecting increasingly strong dynamical noise. We use both the Jacobian-informed injection introduced here and the Jacobian-free injection introduced below in this manner.

We have assumed that $-J$ is an invertible M-matrix. To assess the plausibility of this assumption,
we constrain (\ref{eqn:general_SDE}) to dynamical systems for which the deterministic term $\mu_i$ has the form
\begin{equation}
\label{eqn:mu_i}
 \mu_i = F(X_i) + \sum_{j=1}^Na_{ij}G(X_i, X_j)\,,
\end{equation}
where $A = (a_{ij})_{i,j = 1, \ldots, N}$ is the adjacency matrix of an undirected network. This form of dynamical systems has been studied for dimension reduction \cite{gao2016universal, laurence2019spectral, thibeault2020threefold, masuda2022dimension, thibeault2024low, maclaren2025observing},  information flow and signal propagation on networks \cite{harush2017dynamic, hens2019spatiotemporal}, and EWSs \cite{maclaren2023early, masuda2024anticipating, maclaren2025applicability}. See examples of systems of the form (\ref{eqn:mu_i}) in Appendix \ref{sec:examples_for_M_matrix}.

The Jacobian matrix $J$ of the dynamical system with \eqref{eqn:mu_i} at an equilibrium $\vec{X}^*$ has entries
\begin{equation}\label{eqn:jacobian}
 J_{ij} = \left. \frac{\partial \mu_i}{\partial X_j} \right|_{\vec{X} = \vec{X}^*} = \delta_{ij} \left( F'(X_i^*) + {\sum_{k=1}^N a_{ik} G_1(X_i^*, X_k^*)} \right) + (1-\delta_{ij}) a_{ij}G_2(X_i^*, X_j^*)  \,,
\end{equation}
where $\delta_{ij}$ is the Kronecker delta, and $G_1$ and $G_2$ represent the derivatives of $G(x,y)$ with respect to $x$ and $y$, respectively.

To guarantee that $-J$ is an invertible M-matrix, we assume that
\begin{itemize}
\item {\bf (A1)} the adjacency matrix $A$ is irreducible with zero diagonal entries,
\item {\bf (A2)} the eigenvalues of $J$ are $\lJ{1}, \ldots, \lJ{N}$ with real parts $\Re \lJ{N} \leq \ldots \leq \Re \lJ{1} < 0 $, and $\Re \lJ{1} \rightarrow 0 $ as a bifurcation parameter $u \rightarrow u_{\rm{bif}}$ from the left, where $u = u_{\rm{bif}}$ is the bifurcation point, and
\item {\bf (A3)} the off-diagonal entries $J_{ij} = a_{ij}G_2(X_i^*, X_j^*)$, $i\neq j$, are nonnegative.
\end{itemize}
Assumption {\bf (A1)} is equivalent to a connected network without self-loops, which is a standard assumption. Assumption {\bf (A2)} is equivalent to considering a stable equilibrium of the dynamics that approaches a bifurcation as $u$ increases. This is the situation that studies of EWSs usually consider. Assumption {\bf (A3)} states that pairwise interaction between nodes is positive at equilibrium. We find that various dynamical systems for population dynamics, gene regulation, epidemiology, and ecology in the literature satisfy this requirement; see Appendix \ref{sec:examples_for_M_matrix} for examples. Assumptions {\bf (A2)} and {\bf (A3)} together imply that $-J$ is an invertible M-matrix. 

\subsection{Jacobian-free injection} \label{sec:Jf_injection}

We next approximate the Jacobian-informed injection by one that requires neither the Jacobian nor the adjacency matrix. The construction in (\ref{eqn:exact_injection}) with $\tilde{C}_{\Ji} = I$ gives the design
\begin{align}\label{eqn:S_manu}
\Delta B\Delta B^\top = \beta\left(-J-J^\top\right) - B_eB_e^\top
\end{align}
and $C_{\Ji} = \beta I$. If $-J$ is an invertible M-matrix, then we can write
\begin{equation}
J = -rI + \tilde{J},
\label{eq:J-decompose}
\end{equation}
 with $\tilde{J} \geq 0$ (entrywise nonnegative) and $r > \rho(\tilde{J})$, where $\rho(\tilde{J})$ is the spectral radius of $\tilde{J}$. By the Perron--Frobenius theorem, $\tilde{J}$ has a simple leading eigenvalue $\lT{1} = \rho(\tilde{J})$ with nonnegative right and left eigenvectors $\vec{v}_{1}$ and $\vec{w}_{1}^\top$, normalized so that $\vec{w}_{1}^\top\vec{v}_{1}=1$. Vectors $\vec{v}_{1}$ and $\vec{w}_{1}^\top$ are the leading right and left eigenvectors of $J$, respectively, with the associated eigenvalue $\lJ{1} = -r + \lT{1}$ ($<0$). We write
 \begin{equation}
 \tilde{J} = \lT{1}\,\vec{v}_{1}\vec{w}_{1}^\top + E,
\label{eq:tildeJ-expansion}
 \end{equation}
 where $\lT{1}\,\vec{v}_{1}\vec{w}_{1}^\top$ is a rank-one approximation to $\tilde{J}$, $E = \sum_{i=2}^{N}\lT{i} \vec{v}_i\vec{w}_i^\top$, the eigenvalues of $\tilde{J}$ satisfy $\lT{1} \geq \Re\lT{2} \geq \cdots \geq \Re\lT{N}$, and $\vec{v}_i$ and $\vec{w}_i^\top$ are right and left eigenvectors of $\lT{i}$, respectively. By substituting \eqref{eq:J-decompose}, \eqref{eq:tildeJ-expansion}, and
$B_eB_e^\top = s^2 I + s_{\textnormal{c}}^2\vec{1}\vec{1}^\top$ in \eqref{eqn:S_manu}, we obtain
\begin{align}\label{eqn:S_manu_decomp}
\Delta B\Delta B^\top = \underbrace{\left(2\beta r - s^2\right)I - s_{\textnormal{c}}^2\,\vec{1}\vec{1}^\top}_{\textnormal{terms for design}} \;\underbrace{-\,\beta\lT{1}\left(\vec{v}_{1}\vec{w}_{1}^\top + \vec{w}_{1}\vec{v}_{1}^\top\right)}_{\textnormal{leading residual}} \;\underbrace{-\,\beta\left(E+E^\top\right)}_{\textnormal{remaining residual}} \, .
\end{align}

Let us assume that $J$ is symmetric and use the smallest $\beta$ to inject noise. By setting 
$\tilde{C}_{\Ji} = I$ in \eqref{eq:def-B_0}, we obtain $B_0B_0^\top = -2J$. By substituting this into 
\eqref{eqn:beta}, we obtain
\begin{align} \label{eqn:beta_J_sym}
 \beta = \frac{s^2 + s_{\textnormal{c}}^2 N}{2|\lJ{1}|} \, .   
\end{align}
So far, we have only rewritten the Jacobian-informed injection derived in section~\ref{sec:exact_injection}, assuming that $J$ is symmetric.
In the remainder of this section, we argue that
the leading and remaining residual terms in \eqref{eqn:S_manu_decomp} are negligible under a reasonable assumption, and thus derive a second noise-injection method.

The magnitudes of the leading and the remaining residual terms in (\ref{eqn:S_manu_decomp}) are bounded above by terms that are proportional to 
\begin{align}\label{eqn:proximity}
\eta := \frac{\lT{1}}{r-\lT{1}} = \frac{\lT{1}}{|\lJ{1}|},
\end{align}
which measures the proximity to the bifurcation. More specifically, because $|\lJ{1}| = r-\lT{1} \to 0$ as the bifurcation parameter $u\to u_{\textnormal{bif}}$ (assumption {\bf (A2)}), $\eta$ diverges as the bifurcation is approached unless $r$ approaches zero as $u\to u_{\textnormal{bif}}$. Additionally, using \eqref{eqn:beta_J_sym} and \eqref{eqn:proximity}, we compute the coefficient of the terms labeled as ``terms for design'' on the right-hand side of \eqref{eqn:S_manu_decomp} as
\begin{align}\label{eqn:iso_coeff}
2\beta r - s^2  & = (1+\eta) \,(s^2 + s_{\textnormal{c}}^2 N) -s^2 \notag \\ 
&  = s_{\textnormal{c}}^2 N + \eta\,(s^2 + s_{\textnormal{c}}^2 N)  \,  .
\end{align}
The coefficient of the leading residual term in (\ref{eqn:S_manu_decomp}) is
\begin{equation}
\beta\lT{1} = \tfrac{1}{2}\,\eta\,(s^2 + s_{\textnormal{c}}^2 N)\,.
\label{eq:eta-prop-1}
\end{equation}
The Frobenius norm of the remaining residual term is bounded as
\begin{equation}
\tfrac{\lVert E\rVert_F}{|\lJ{1}|}\,(s^2 + s_{\textnormal{c}}^2 N) \leq \eta \, (N-1)\, (s^2 + s_{\textnormal{c}}^2 N) \,.
\label{eq:eta-prop-2}
\end{equation}
We assume that $\eta$ is close to zero, which implies that the dynamical system is not close to the bifurcation (because $\eta$ diverges as $u\to u_{\textnormal{bif}}$). Under this assumption, the leading and remaining residual terms are negligible because of
\eqref{eq:eta-prop-1} and \eqref{eq:eta-prop-2}.
Then, the right-hand side of \eqref{eqn:S_manu_decomp} reduces to $N s_{\textnormal{c}}^2 \, I - s_{\textnormal{c}}^2\vec{1}\vec{1}^\top$ such that $\Delta B \Delta B^\top \approx N s_{\textnormal{c}}^2\, I - s_{\textnormal{c}}^2\,\vec{1}\vec{1}^\top$. We therefore propose to inject noise
\begin{align}\label{eqn:S_des}
\Delta B_{\Jf}\Delta B_{\Jf}^\top = N s_{\textnormal{c}}^2\, I - s_{\textnormal{c}}^2\,\vec{1}\vec{1}^\top 
\end{align}
away from the bifurcation. We call this method the Jacobian-free injection. Note that the Jacobian-free injection only requires parameter $s_{\textnormal{c}}$ of external noise mixing matrix $B_e$.

\subsection{Jacobian-informed noise injection reduces fluctuations in the EWS}

Given a sample covariance matrix $\widehat{C}$ from observations of $\{ X_1, \ldots, X_N \}$, we propose to use EWSs given by $\hat{V} = \frac{1}{N}\sum_{i=1}^N \widehat{C}_{ii}$ normalized by its value at the initial value of the bifurcation parameter.
We compare performances of $\hat{V}$ between before and after noise injection. In this section, we show theoretical results for EWSs from the Jacobian-informed noise injection.

\begin{definition}\label{def:ews}
Let $u_0 < u_{\rm{bif}}$ be the initial value of the bifurcation parameter and $u \in [u_0, u_{\rm{bif}})$ be a bifurcation parameter for the original system that satisfies {\bf (A1)--(A3)}. Let $\Delta B$ be the noise mixing matrix for Jacobian-informed injection constructed with Jacobian $J_0$, where $J_0$ is evaluated at an equilibrium for $u = u_0$. Let $C_{\rm{org}}(u)$ and $C_{\Ji}(u)$ be the covariance matrices of the OU processes of the original system and the system with Jacobian-informed noise injection at $u \in [u_0, u_{\rm{bif}})$, respectively. We then define the unnormalized EWSs
\begin{align}
 V_{\rm{org}}(u) & = \frac{1}{N}\sum_{i=1}^N \left(C_{\rm{org}}(u) \right)_{ii}
\end{align}
and
\begin{align}
 V_{\Ji}(u) & = \frac{1}{N}\sum_{i=1}^N \left(C_{\Ji}(u) \right)_{ii}\,.
\label{eq:def-EWS-unnorm}
\end{align}
We also define the normalized EWSs
\begin{align}
 V^\bullet_{\rm{org}}(u_0, u) & = \frac{V_{\textnormal{org}}(u)}{V_{\textnormal{org}}(u_0)}
\end{align}
and
\begin{align}
 V^\bullet_{\Ji}(u_0, u) & = \frac{V_{\Ji}(u)}{V_{\Ji}(u_0)} \,.
\label{eq:def-EWS}
\end{align}

\end{definition}

As an analytically tractable quality measurement of EWSs, we use the coefficient of variation (CV), i.e., the standard deviation divided by the expectation,
of the unnormalized EWSs (i.e., of $V_{\rm{org}}$ and $V_{\Ji}$). Normalizing the EWS does not change the CV as a function of $u \in [u_0, u_{\rm{bif}})$.
Let $C$ be the covariance matrix of an OU process (\ref{eqn:OU_org}) or (\ref{eqn:OU_inj}). Let $\textnormal{CV}(C, L) $ denote the coefficient of variation of $V = \frac{1}{N}\sum_{i=1}^N C_{ii}$ estimated from sample covariances using $L$ samples of $X_i$ at equilibrium. 
We propose to use the node covariance averaged over all nodes rather than a single node's covariance because we expect that the averaging reduces fluctuation of the EWS without much changing its expectation \cite{masuda2024anticipating}.
It holds true that
 \begin{align}\label{eqn:CV_formula}
 \textnormal{CV}(C, L) = \frac{\sqrt{\frac{2}{N^2(L-1)}\sum_{i=1}^N\sum_{j = 1}^N (C_{ij})^2}}{\frac{1} {N}\sum_{i=1}^NC_{ii}} \, ,
 \end{align}
where the numerator and denominator of the right hand side of (\ref{eqn:CV_formula}) are the standard deviation and mean of $V$, respectively
\cite{masuda2024anticipating}.

We explore the possibility to improve EWSs in the sense of reduced CV by applying the Jacobian-informed injection. The following proposition gives a lower bound for $\textnormal{CV}(C,L)$.
\begin{proposition} \label{prop:cv_optimal}
For an arbitrary covariance matrix $C$, we obtain
 \begin{align}
 \textnormal{CV}(C,L) \geq \sqrt{\frac{2}{N(L-1)} } \,.
\label{eq:CV(C)-lower-bound}
 \end{align}
In addition, the equality in \eqref{eq:CV(C)-lower-bound} holds true if and only if $C = \beta I$ for a positive $\beta$.
\end{proposition}
\begin{proof}
 We have
 \begin{align}
 \textnormal{CV}(C,L) & = \frac{\sqrt{\frac{2}{(L-1)}\sum_{i=1}^N\sum_{j = 1}^N (C_{ij})^2}}{\sum_{i=1}^NC_{ii}} \notag \\
 & \geq \sqrt{\frac{2}{(L-1)}} \frac{\sqrt{\sum_{i=1}^N(C_{ii})^2}}{\sum_{i=1}^NC_{ii}} \notag \\
 & \geq \sqrt{\frac{2}{(L-1)}} \frac{1}{\sqrt{N}} \,.
 \end{align}
 The last inequality follows from $\sum_{i=1}^NC_{ii} \leq \sqrt{N} \sqrt{\sum_{i=1}^N C_{ii}^2}$, which obeys from the Cauchy--Schwarz inequality.

If $C = \beta I$, then
 \begin{align}
 \textnormal{CV}(C,L) & = \sqrt{\frac{2}{(L-1)}} \frac{\sqrt{\sum_{i=1}^N\beta^2}}{\sum_{i=1}^N \beta }\notag \\
 & = \sqrt{\frac{2}{(L-1)}} \frac{1}{\sqrt{N}} \,.
 \end{align}
On the contrary, if $\textnormal{CV}(C,L) = \sqrt{\frac{2}{N(L-1)}}$, then $\sqrt{N} \sqrt{\sum_{i=1}^N\sum_{j=1}^N\left(C_{ij}\right)^2} = \sum_{i=1}^NC_{ii}$. By the Cauchy--Schwarz inequality, we obtain $\sqrt{N} \sqrt{\sum_{i=1}^N\sum_{j=1}^N\left(C_{ij}\right)^2} = \sum_{i=1}^NC_{ii} \leq \sqrt{N} \sqrt{\sum_{i=1}\left(C_{ii}\right)^2}$, so $C_{ij} = 0$ if $i\neq j$.
Because the Cauchy--Schwarz inequality holds true with equality if and only if vectors $[1,\ldots,1]^\top$ and $[C_{11}, \ldots, C_{NN}]^\top$ are parallel, it must hold true that $[C_{11}, \ldots, C_{NN}]^\top = \beta [1,\ldots,1]^\top$ for some scalar $\beta$ if $\textnormal{CV}(C,L) = \sqrt{\frac{2}{N(L-1)}}$. Therefore, we conclude that $C = \beta I$.
\end{proof}

From Proposition \ref{prop:cv_optimal}, it follows that $\sqrt{2/[N(L-1)]}$ is the minimum value that $\textnormal{CV}(C,L)$ can take over all covariance matrices $C$. We have also shown that this value is attained when $C$ is a multiple of the identity matrix. In particular, the Jacobian-informed injection gives $C_{\Ji}(u_0) = \beta I$ and therefore
\begin{align} \label{eqn:CV_reduction}
 \textnormal{CV}(C_{\textnormal{org}}(u_0),L) \geq \textnormal{CV}(C_{\Ji}(u_0),L) = \sqrt{\frac{2}{N(L-1)}} \,.
\end{align}

\begin{remark*} \label{remark:multiple_identity}
In the preceding paragraph, in addition to {\bf (A1)--(A3)}, we assumed that we can obtain $C_{\Ji} = \beta I$. A sufficient condition for obtaining $C_{\Ji} = \beta I$ is that the Jacobian is symmetric (because $-J-J^\top = -2J$ is positive definite by {\bf (A2)} in this case). Another sufficient condition for $C_{\Ji} = \beta I$ is that $J\vec{1} <0$ and $J^\top\vec{1}<0$. This condition follows from the construction of $\tilde{C}_{\Ji}$ (see the remark at the end of Appendix \ref{sec:proof_prop_M_matrix}). In Section \ref{sec:examples_numerical_results}, we consider a dynamical system on networks for which the Jacobian is symmetric such that $C_{\Ji} = \beta I$.
\end{remark*}

\section{Numerical results} \label{sec:examples_numerical_results}

\subsection{Coupled double-well dynamics}\label{sec:double-well}

In numerical simulations, we use the coupled double-well dynamics given by
\begin{align}
\label{eqn:double_well_SDE}
 \mathrm{d}X_i = \left[-(X_i-r_1)(X_i - r_2)(X_i - r_3) + D {\sum_{j=1}^N} a_{ij}X_j + u\right] \mathrm{d}t + s \left( \mathrm{d} \vec{W} \right)_i + s_{\textnormal{c}}\, \mathrm{d}W_{\textnormal{c}} \,,
\end{align}
where the parameters $r_1,r_2,r_3$, with $r_1 < r_2 < r_3$, and $u$ is the bifurcation parameter.
If there is neither coupling term, $u$, nor dynamical noise, the double-well dynamics has two stable equilibria $X_i^* = r_1$ and $X_i^* = r_3$, which are interspersed by an unstable equilibrium in the middle at $X_i^* = r_2$. Therefore, as $u$ varies, the coupled double-well dynamics also tend to show
switching behavior of the equilibrium between $X_i^*$ near $r_1$ and $X_i^*$ near $r_3$, depending on the coupling term. 
In most cases, the system (\ref{eqn:double_well_SDE}) has tipping points in which $X_i$ at equilibrium
tips from a low (i.e., near $r_1$) to high (i.e., near $r_3$) state as $u$ gradually increases from the small initial value through $u = u_{\rm{bif}}$. System (\ref{eqn:double_well_SDE}) is an instance of \eqref{eqn:general_SDE} in the form of \eqref{eqn:mu_i}, where $F(x) = -(x-r_1)(x - r_2)(x - r_3) + u$ and $G(x,y) = D y$. The coupled double-well dynamical system has been used as a model of climate tipping cascades \cite{wunderling2020basin} and population extinction in ecology \cite{johnson2018resilience}, and in studies of EWSs on networks \cite{maclaren2023early, masuda2024anticipating, maclaren2025applicability, yu2026using}.

Let $u$ ($< u_{\rm{bif}}$) be a value of the bifurcation parameter for which system (\ref{eqn:double_well_SDE}) resides at a low stable equilibrium $\vec{X}^* = [X_1^*, \ldots, X_N^*]^\top$, where $X_i^*$ is low for all $i$. The Jacobian of the deterministic part of (\ref{eqn:double_well_SDE}) at this equilibrium is given by
\begin{align}\label{eqn:jacobian_dw_general}
 J = \diag\{F'(X_1^*), \ldots, F'(X_N ^*)\} + D A \, .
\end{align}

\begin{remark*}
If $u<u_{\rm{bif}}$, then system (\ref{eqn:double_well_SDE}) satisfies {\bf (A1)--(A3)}, and the corresponding matrix $-J$ is a symmetric M-matrix. We can then use the Jacobian-informed injection to obtain a diagonal covariance matrix, $C_{\Ji}(u) = \beta I$.
\end{remark*}

\subsection{Reduction of correlations between node states}
\label{sec:numerical_more_diagonal}

In this section, we numerically assess how effectively the proposed noise injections reduce correlations between node states. We use the coupled double-well system given by \eqref{eqn:double_well_SDE} on the five networks described in Appendix~\ref{sec:appendix_networks}. Throughout the numerical simulations, we set $r_1=1$, $r_2=3$, and $r_3=5$, as in \cite{maclaren2023early, masuda2024anticipating}, and fix the intensity of the independent noise at $s=0.05$. We vary the coupling strength $D$ and the intensity of the common noise, $s_{\textnormal{c}}$. For each fixed $D \in [0.3,0.7]\,D_{\textnormal{bif}}$, where $D_{\textnormal{bif}}$ is the coupling strength at which the first bifurcation occurs at $u=0$, and fixed $s_{\textnormal{c}}$, we design the injected noise at $u=u_0=0$ and keep it fixed as $u$ increases toward the first bifurcation. Thus, $u$ is the only bifurcation parameter varied along each EWS trajectory.

We estimate the EWS by sampling the nonlinear dynamics at quasi-equilibrium. At each value of $u$, we integrate \eqref{eqn:system_no_yes_injection} for the double-well system, using the mixing matrix for either the Jacobian-informed or the Jacobian-free injection; without injection, we set $\Delta B=0$. We use the Euler--Maruyama method with time step $\Delta t=5\times10^{-3}$ and initial condition $\vec{X}=\vec{1}$, placing all nodes near their lower equilibrium states. We discard a burn-in period of $20$ time units to reach approximate stationarity and then record $L=100$ samples at regular intervals of $4$ time units, so that consecutive samples are approximately independent. We compute the sample covariance matrix from these samples and use the average of its diagonal entries as the EWS. We repeat this procedure at each $u$ value as $u$ increases from $u_0=0$ toward $u_{\textnormal{bif}}$, stopping when the first node crosses the unstable middle equilibrium.

We first evaluate the reduction of correlations at the design point, $u=u_0$. For a covariance matrix $C$, the Pearson correlation matrix $\rho=(\rho_{ij})$ has entries
$\rho_{ij}=C_{ij}/\sqrt{C_{ii}C_{jj}}$.
We quantify the magnitude of correlations between distinct nodes by the mean absolute off-diagonal entry,
\begin{align}\label{eqn:mean_abs_offdiag}
\langle|\rho_{ij}|\rangle_{i\neq j}
= \frac{2}{N(N-1)}
\sum_{i=1}^{N}\sum_{j=1}^{i-1}|\rho_{ij}| \,.
\end{align}

\begin{figure}[H]
\centering
\includegraphics[width=\textwidth]{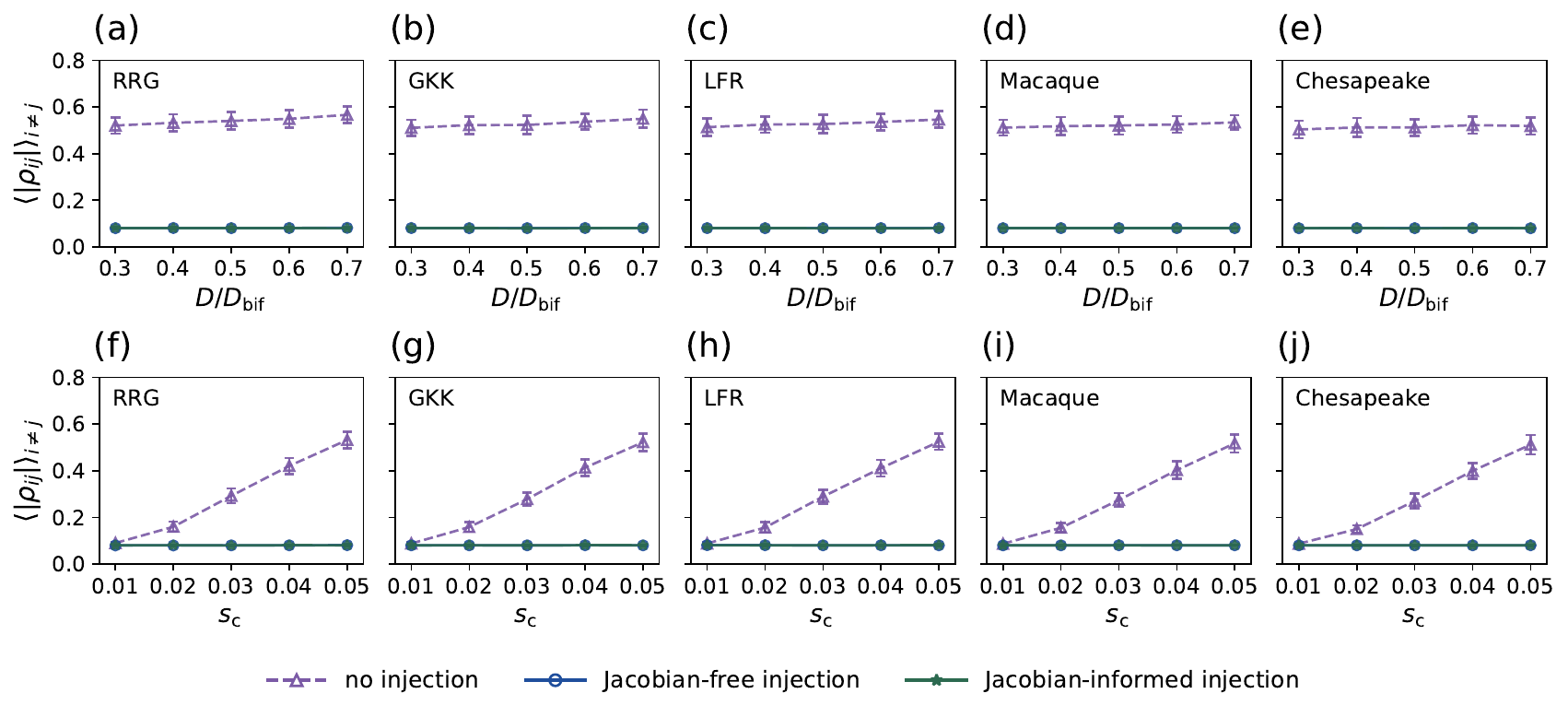}
\caption{Mean absolute off-diagonal correlation $\langle|\rho_{ij}|\rangle_{i\neq j}$ at $u_0=0$ for the five networks. Panels (a)--(e) show the correlation as a function of the coupling strength $D$ at $s_{\textnormal{c}}=0.05$. Panels (f)--(j) show the correlation as a function of the common-noise intensity $s_{\textnormal{c}}$ at $D=0.4\,D_{\mathrm{bif}}$. We compare no injection, the Jacobian-informed injection, and the Jacobian-free injection. Each correlation matrix is estimated from $L=100$ samples of $\vec{X}$ after a burn-in period. Markers and error bars represent the mean and standard deviation, respectively, over $100$ realizations.}
\label{fig:rho_reduction}
\end{figure}

Figure~\ref{fig:rho_reduction} shows the mean absolute off-diagonal correlation at $u_0=0$ for the Jacobian-informed injection, the Jacobian-free injection, and no injection. For each network, we vary either the coupling strength $D$ at $s_{\textnormal{c}}=0.05$ or the common-noise intensity $s_{\textnormal{c}}$ at $D=0.4\,D_{\textnormal{bif}}$. At $D=0.4\,D_{\textnormal{bif}}$, the parameter $\eta=\lT{1}/(r-\lT{1})$ is relatively small: its values are $0.118$, $0.251$, $0.169$, $0.272$, and $0.288$ for the RRG, GKK, LFR, Macaque, and Chesapeake networks, respectively. These values support the approximation used for deriving the Jacobian-free injection. Without injection, the node states are strongly correlated. Both injection methods reduce the mean absolute off-diagonal correlation to approximately $0.08$ on every network, substantially below the values obtained without injection.

We define the injected noise power by $P:=\operatorname{Trace}(\Delta B\Delta B^\top)=\lVert\Delta B\rVert_F^2$,
the total variance of the injected noise per unit time, summed over all nodes. This definition is analogous to the definition of signal power as the trace of its covariance matrix \cite{telatar1999capacity}. For the symmetric Jacobian considered here, using $\beta$ from \eqref{eqn:beta_J_sym}, the Jacobian-informed injection has power
\begin{equation}
P_{\Ji}
= \frac{(s^2+Ns_{\textnormal{c}}^2) T}{\lambda_{\min}(-J_0-J_0^\top)} - N(s^2+s_{\textnormal{c}}^2),
\end{equation}
where $T=\operatorname{Trace}(-J_0-J_0^\top)$, and we remind that
$\lambda_{\min}(-J_0-J_0^\top)$ is the smallest eigenvalue of $-J_0-J_0^\top$.
The Jacobian-free injection has power
\begin{equation}
P_{\Jf}
=\operatorname{Trace}(\Delta B_{\Jf}\Delta B_{\Jf}^\top)
=s_{\textnormal{c}}^2N(N-1).
\end{equation}
Therefore,
\begin{equation}
P_{\Ji}-P_{\Jf}
=(s^2+Ns_{\textnormal{c}}^2)\left(\frac{T}{\lambda_{\min}(-J_0-J_0^\top)}-N\right).
\end{equation}
Because $-J_0-J_0^\top$ is positive definite, $T\geq N\lambda_{\min}(-J_0-J_0^\top)$, and hence $P_{\Ji}\geq P_{\Jf}$. Table~\ref{tab:power} shows that the Jacobian-free injection uses 11--20\% less noise power than the Jacobian-informed injection across the five networks at $D=0.4\,D_{\mathrm{bif}}$ and $s_{\textnormal{c}}=0.05$.

\begin{table}[t]
\centering
\caption{Injected noise power for the Jacobian-informed and Jacobian-free injections on the five networks. The noise is designed at $u_0=0$, with $D=0.4\,D_{\mathrm{bif}}$ and $s_{\textnormal{c}}=0.05$.}
\label{tab:power}
\begin{tabular}{l*{5}{>{\centering\arraybackslash}p{1.6cm}}}
\hline
 & RRG & GKK & LFR & Macaque & Chesapeake \\
\hline
$N$ & 30 & 30 & 30 & 47 & 39 \\
$P_{\Ji}$ & 2.45 & 2.50 & 2.47 & 6.39 & 4.62 \\
$P_{\Jf}$ & 2.18 & 2.18 & 2.18 & 5.41 & 3.71 \\
\hline
\end{tabular}
\end{table}

We next examine whether the Jacobian-free injection minimizes correlations within the family of injections
$\Delta B\Delta B^\top=c^2I+b\vec{1}\vec{1}^\top$
at the fixed power $P=s_{\textnormal{c}}^2N(N-1)$. The Jacobian-free injection corresponds to $c^2=Ns_{\textnormal{c}}^2$ and $b=-s_{\textnormal{c}}^2$. The fixed-power constraint gives
$c^2=s_{\textnormal{c}}^2(N-1)-b$,
so this family is parameterized by $b$ alone. The injected-noise covariance matrix is positive semidefinite if and only if
$-1\leq b/s_{\textnormal{c}}^2\leq N-1$
(see Appendix~\ref{sec:b_sc} for the proof).

Figure~\ref{fig:bsweep_rho_D} shows how the mean absolute off-diagonal correlation depends on $b/s_{\textnormal{c}}^2$ for several combinations of $D$ and $s_{\textnormal{c}}$. The value $b/s_{\textnormal{c}}^2=-1$ corresponds to the Jacobian-free injection. For every network and parameter combination examined, the Jacobian-free injection yields the smallest mean absolute off-diagonal correlation among the injections tested in the equal-power family.

\begin{figure}[H]
\centering
\includegraphics[width=\textwidth]{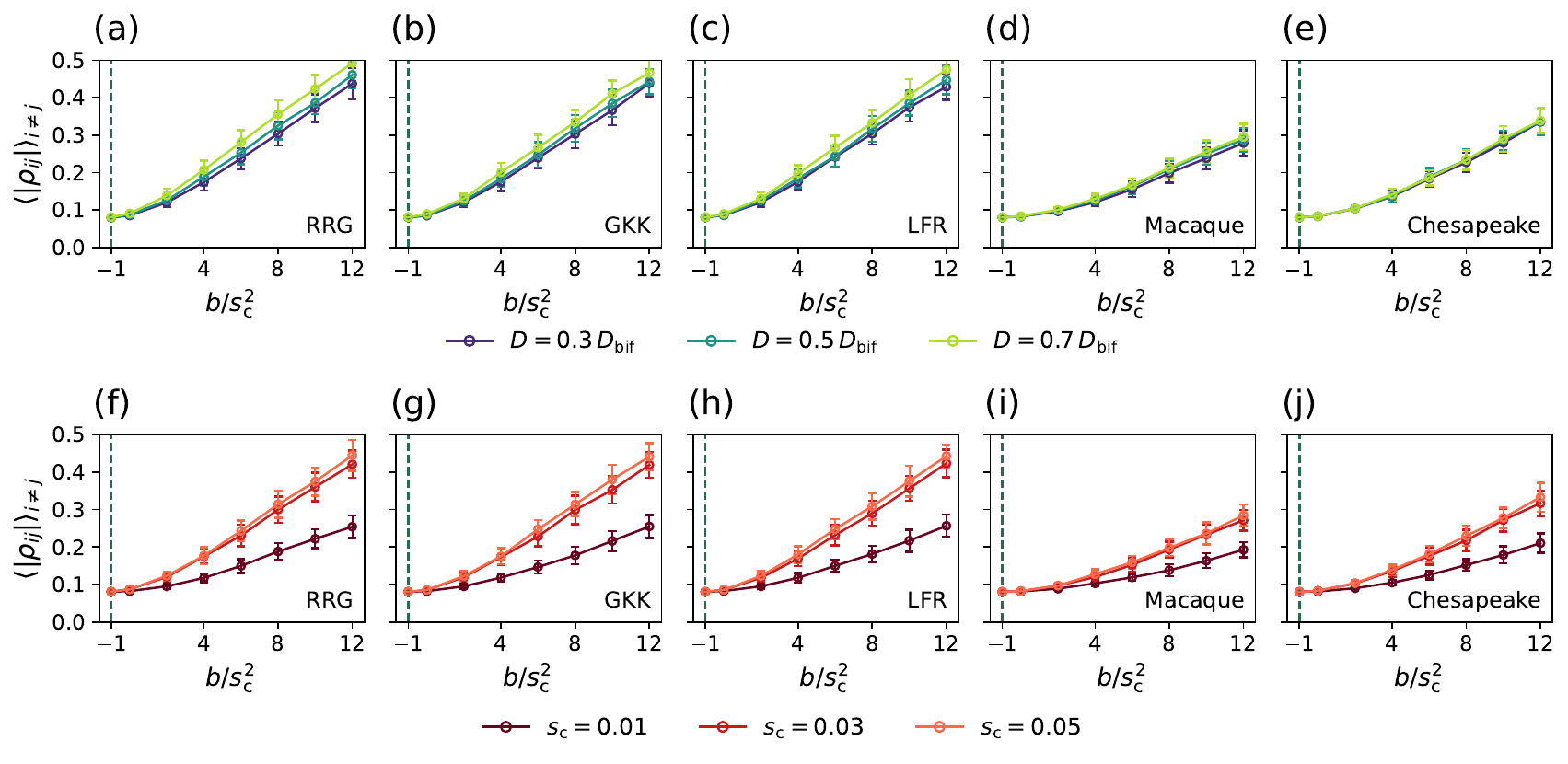}
\caption{Mean absolute off-diagonal correlation $\langle|\rho_{ij}|\rangle_{i\neq j}$ at $u_0=0$ for the equal-power family of injections $\Delta B\Delta B^\top=c^2I+b\vec{1}\vec{1}^\top$, as a function of $b/s_{\textnormal{c}}^2$. The injected noise power is fixed at $P=s_{\textnormal{c}}^2N(N-1)$. Panels (a)--(e) show results for coupling strengths $D/D_{\textnormal{bif}}\in\{0.3,0.5,0.7\}$ at $s_{\textnormal{c}}=0.05$. Panels (f)--(j) show results for common-noise intensities $s_{\textnormal{c}}\in\{0.01,0.03,0.05\}$ at $D=0.4\,D_{\textnormal{bif}}$. The Jacobian-free injection corresponds to $b/s_{\textnormal{c}}^2=-1$. Other conventions are the same as in Figure~\ref{fig:rho_reduction}.}
\label{fig:bsweep_rho_D}
\end{figure}

\subsection{Reduction of the coefficient of variation} \label{sec:reduction_CV}

In this section, we investigate whether the Jacobian-informed and Jacobian-free injections reduce the coefficient of variation (CV) of the EWS relative to the case without noise injection. The CV attains its theoretical minimum, $\sqrt{2/[N(L-1)]}$, if and only if $C$ is proportional to the identity matrix (Proposition~\ref{prop:cv_optimal}). For the symmetric Jacobian considered here, the Jacobian-informed injection achieves this minimum at the design point (see \eqref{eqn:CV_reduction}). Because the Jacobian-free injection approximates the Jacobian-informed injection, we expect it to yield a CV close to this minimum as well.

\begin{figure}[H]
\centering
\includegraphics[width=\textwidth]{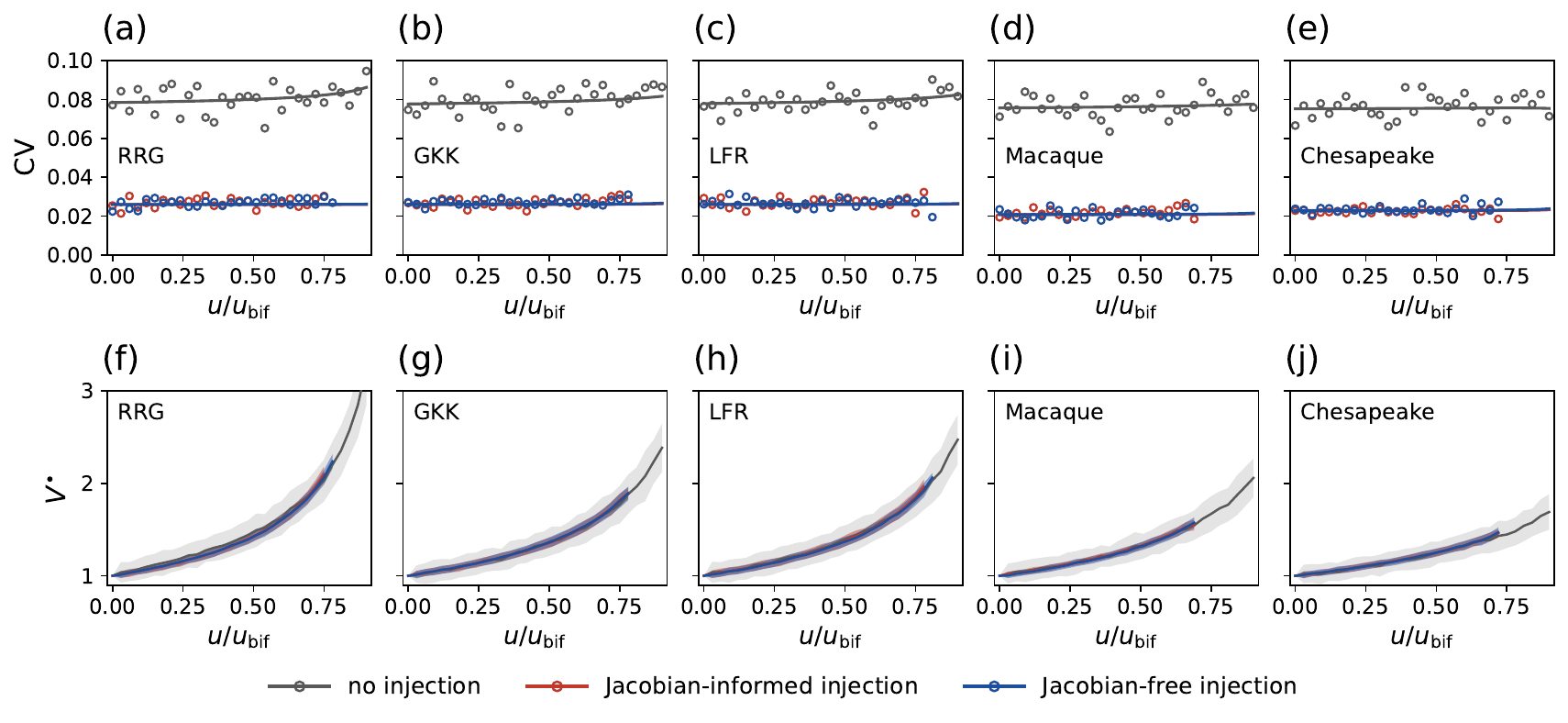}
\caption{Coefficient of variation $\textnormal{CV}$ (panels (a)--(e)) and normalized EWS trajectory $V^\bullet$ (panels (f)--(j)) as a function of $u/u_{\textnormal{bif}}$ for the five networks, at $s_{\textnormal{c}}=0.05$ and $D=0.4\,D_{\textnormal{bif}}$. We compare no injection, the Jacobian-informed injection, and the Jacobian-free injection. In panels (a)--(e), markers show the standard deviation of the EWS across $100$ runs divided by its mean, with each run using $L=100$ samples. Solid curves show the theoretical CV from \eqref{eqn:CV_formula}, computed by solving the Lyapunov equation at each $u$. In panels (f)--(j), solid lines show the mean of $V^\bullet$ over the same $100$ runs, and the shaded band around each line corresponds to one standard deviation of $V^\bullet$ about the mean.}
\label{fig:CV_reduction}
\end{figure}

Figure~\ref{fig:CV_reduction} shows the CV (panels (a)--(e)) and the corresponding normalized EWS trajectory $V^\bullet(u)$ (panels (f)--(j)) as the bifurcation parameter approaches the first bifurcation. We compare the Jacobian-informed injection, the Jacobian-free injection, and no injection on the five networks, at $s_{\textnormal{c}}=0.05$ and $D=0.4\,D_{\textnormal{bif}}$. In panels (a)--(e), solid curves show the theoretical CV computed from \eqref{eqn:CV_formula}, using the stationary covariance matrix obtained by solving the Lyapunov equation at each $u$. Circle markers show the CV estimated across $100$ runs of the nonlinear stochastic dynamics, with the EWS in each run computed from $L=100$ samples. Without injection, the CV remains substantially above the theoretical minimum over the range of $u$ examined (see the gray curves and circles in Figure~\ref{fig:CV_reduction}(a)--(e)). Both noise injections yield CV values close to the minimum on every network throughout this range (see the red and blue curves and circles).

In panels (f)--(j) of Figure~\ref{fig:CV_reduction}, solid lines show the mean normalized EWS over the same realizations. Both noise injections reduce relative fluctuations in the EWS, while the mean normalized trajectories remain similar among the three cases. These results suggest that designed noise injection can improve the reliability of the averaged variance EWS without substantially changing its mean normalized trajectory. In particular, the Jacobian-free injection achieves a similar improvement to the Jacobian-informed injection while using less noise power. In the next section, we evaluate whether this reduction in relative fluctuations also improves the monotonic increase of the EWS toward the tipping point.

\subsection{Increase in Kendall $\tau$} \label{sec:kendall_tau_improvement}

\begin{figure}[H]
\centering
\includegraphics[width=\textwidth]{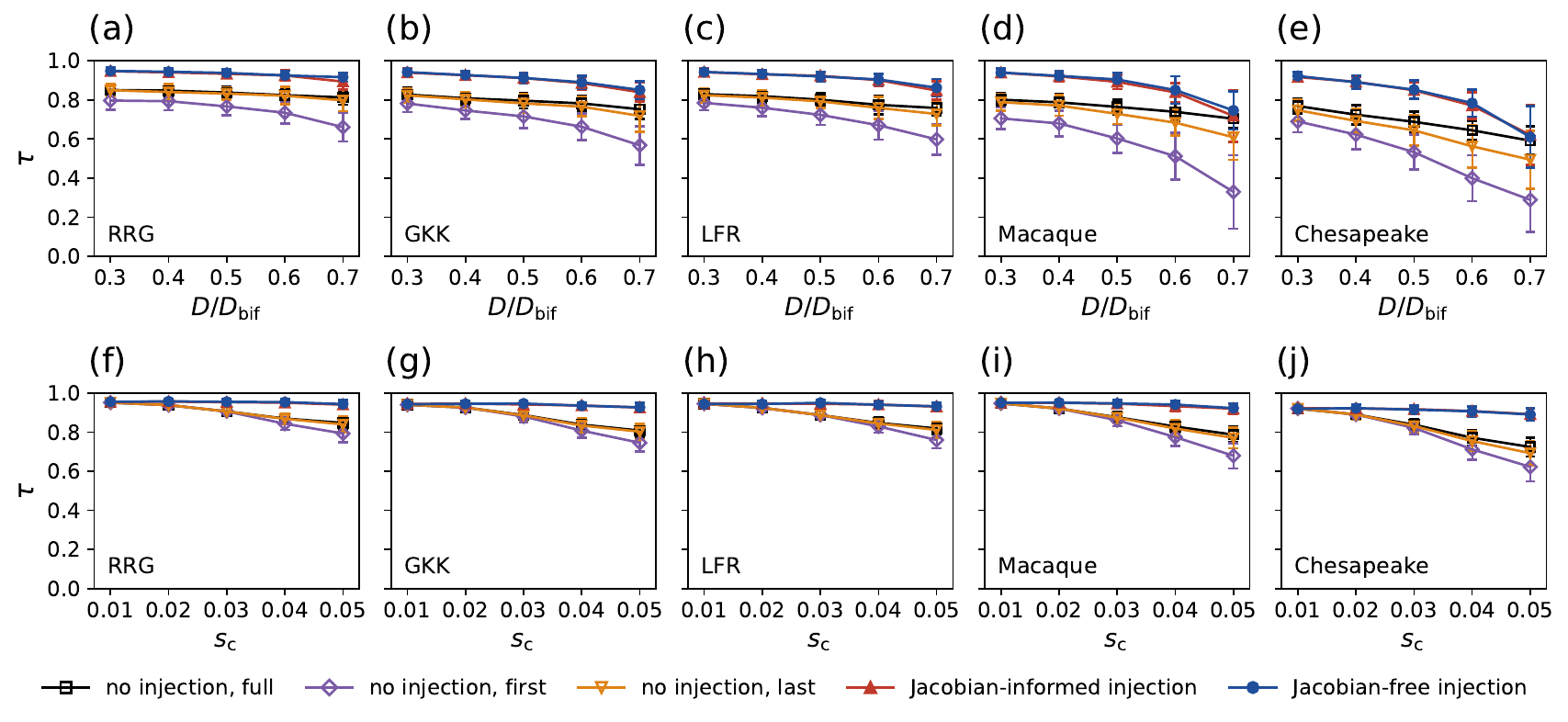}
\caption{Kendall's $\tau$ of the EWS for the five networks used in Figure \ref{fig:rho_reduction}. Panels (a)--(e) show $\tau$ as a function of the coupling strength $D$, at $s_{\textnormal{c}}=0.05$. Panels (f)--(j) show $\tau$ as a function of the common-noise intensity $s_{\textnormal{c}}$, at $D=0.4\,D_{\textnormal{bif}}$. We compare five scenarios: no injection using all available $u$ values (no injection, full), no injection using only the first $m$ values of $u$ (no injection, first), no injection using only the last $m$ values (no injection, last), Jacobian-informed injection, and Jacobian-free injection. Here, $m$ is the average number of $u$ values reached before the first node tips with noise injection. Markers and error bars represent the mean and standard deviation, respectively, over $100$ runs for each scenario.}
 \label{fig:tau_improvement}
\end{figure}

A complementary and widely used measure of EWS quality is Kendall's $\tau$, which quantifies how monotonically the EWS increases as the bifurcation parameter $u$ approaches the bifurcation \cite{dakos2012methods, chen2022practical}. We compute Kendall's $\tau$ between $u$ and the unnormalized EWS $\hat{V}=\frac{1}{N}\sum_{i=1}^{N}\hat{C}_{ii}$; normalization by a positive constant does not affect $\tau$. Figure \ref{fig:tau_improvement} shows the mean and standard deviation of $\tau$ over $R=100$ runs. The Jacobian-informed and Jacobian-free injections yield approximately the same $\tau$ values, both substantially larger than those obtained without injection. Thus, the Jacobian-free injection achieves comparable performance to the Jacobian-informed injection while injecting less noise power.

Additional dynamical noise tends to induce tipping earlier as the bifurcation parameter increases. Consequently, $\tau$ is generally computed from fewer $(u,\hat{V})$ pairs in the cases with noise injection than in the case without injection. To examine whether the larger $\tau$ values under noise injection are an artifact of these shorter observation windows, we also compute $\tau$ for the runs without injection using matched numbers of data points. For each combination of coupling strength $D$ and common-noise intensity $s_{\textnormal{c}}$, we define $m$ as the average number of $u$ values reached before the first node tips across the $200$ runs with noise injection (i.e., $100$ under each injection method), rounded to the nearest integer. We then recompute $\tau$ for each of the $100$ runs without injection using either its first $m$ or its last $m$ data points, as shown in Figure \ref{fig:tau_improvement}. Both matched-window comparisons yield smaller $\tau$ values than those obtained from the full runs without injection. Therefore, the improvement under noise injection is not explained by the shorter observation windows.

\section{Conclusions}\label{sec:discussion}

We introduced the idea of injecting carefully designed dynamical noise to improve early warning of bifurcations in networked systems. Contrary to a usual expectation that additional dynamical noise degrades EWSs, we showed that it can improve their reliability under two protocols, which we named the Jacobian-informed and Jacobian-free noise injections. We designed both methods to decorrelate stationary fluctuations around a stable equilibrium of the deterministic dynamics. Averaging the sample variances over nodes can then reduce relative fluctuations in the resulting EWS more effectively than without noise injection. We established theoretical conditions for this improvement and demonstrated it numerically for coupled double-well dynamics on model and empirical networks. Specifically, both Jacobian-informed and Jacobian-free injections improved variance-based EWSs by reducing their coefficient of variation and increasing Kendall's $\tau$ as the first tipping point was approached. These results suggest a constructive role for dynamical noise in anticipating critical transitions. This role differs from other constructive uses of noise and perturbations, including stochastic resonance \cite{gammaitoni1998stochastic}, coherence resonance \cite{lindner2004effects}, noise-induced transitions \cite{horsthemke1984noise}, and reconstruction of network connectivity from observed dynamics \cite{timme2007revealing, casadiego2017model}.

The Jacobian-informed and Jacobian-free injections differ in the information they require. The Jacobian-informed injection uses the Jacobian $J_0$ at the design value of the bifurcation parameter, $u_0$, and the external noise mixing matrix $B_e$. The Jacobian-free injection requires only the common-noise intensity $s_{\textnormal{c}}$. Our numerical results show that the two methods achieve similar performance, while the Jacobian-free injection uses less noise power. This lower noise requirement may help limit signal degradation and reduce the risk of premature tipping. A natural extension is to estimate the Jacobian from observations of the node states \cite{deyle2016tracking, barter2021closed}, which would allow the Jacobian-informed injection to be designed without a known model of dynamical system. We leave this extension, together with estimation of $s_{\textnormal{c}}$ and $B_e$ from data, for future work.

We used $L=100$ samples to estimate covariance matrices at each bifurcation parameter value. Nevertheless, obtaining sufficiently many approximately independent observations at each bifurcation parameter value may be difficult in practice. Furthermore, finite-sample fluctuations can obscure the correlation reduction achieved by noise injection. This limitation may be particularly relevant when correlations are already weak, for example, in sparsely coupled systems far from a bifurcation. Despite these limitations, our results suggest an alternative to viewing dynamical noise solely as a source of EWS degradation: appropriately structured noise injection can make the approach to a tipping point easier to detect. More broadly, these findings motivate further study of how the structure, rather than simply the intensity, of dynamical noise shapes the reliability of early warning signals.

\appendix
\titleformat{\section}[hang]{\normalfont\Large\bfseries}{Appendix \thesection:}{0.5em}{}

\section{Proof of Proposition \protect\ref{prop:lyapunov_inj}}
\label{sec:appendix_lyapunov}

We use the following result (see Section 4.5.6 of \cite{gardiner2009stochastic} for a proof). Let $\vec{W}''$ be an $m$-dimensional Wiener process. Let $A$ and $B$ two $m\times m$ matrices. Then, the covariance matrix for the OU process
\begin{equation}
\mathrm{d}\vec{Z} = A\vec{Z}\mathrm{d}t + B\mathrm{d}\vec{W}''
\end{equation}
in the equilibrium, denoted by $C$, satisfies the Lyapunov equation
\begin{align} \label{eqn:Lyapunov_appendix}
 -AC - CA^\top = BB^\top \,.
\end{align}
Now let $\vec{W}$ and $\vec{W}'$ be two independent $N$-dimensional Wiener processes. Let $m = 2N$ and $\vec{W}''$ be the concatenation of the vectors $\vec{W}$ and $\vec{W}'$ representing sources of external noise and noise injection, respectively. Let $A $, $B$, and $C$ be the $2N \times 2N$ block matrices

\begin{equation}
\renewcommand{\arraystretch}{1.45}
A = \left[\begin{array}{ c | c }
 J & 0 \\
 \hline
 0 & 0
 \end{array}\right], \quad
 B = \left[\begin{array}{ c | c }
 B_e & \Delta B \\
 \hline
 0 & 0
 \end{array}\right], \quad
 C = \left[\begin{array}{ c | c }
 C_{\Ji} & 0 \\
 \hline
 0 & 0
 \end{array}\right]\,.
 \label{eq:ABC-2N}
\end{equation}

Note that the variables $Z_1, \ldots, Z_N$ of the OU process $\mathrm{d}\vec{Z} = A\vec{Z}\mathrm{d}t + B\mathrm{d}\vec{W}''$ correspond to the system injected with noise and the dummy variables $Z_{N+1}, \ldots, Z_{2N}$ are constants. By substituting \eqref{eq:ABC-2N} in \eqref{eqn:Lyapunov_appendix}, we obtain
\begin{equation}
\renewcommand{\arraystretch}{1.45}
- \left[\begin{array}{ c | c }
 J & 0 \\
 \hline
 0 & 0
 \end{array}\right] \left[\begin{array}{ c | c }
 C_{\Ji} & 0 \\
 \hline
 0 & 0
 \end{array}\right] - \left[\begin{array}{ c | c }
 C_{\Ji} & 0 \\
 \hline
 0 & 0
 \end{array}\right] \left[\begin{array}{ c | c }
 J^\top & 0 \\
 \hline
 0 & 0
 \end{array}\right] = \left[\begin{array}{ c | c }
 B_e & \Delta B \\
 \hline
 0 & 0
 \end{array}\right]\left[\begin{array}{ c | c }
 B_e^\top & 0 \\
 \hline
 \Delta B^\top & 0
 \end{array}\right] \, .
\label{eq:2N-block}
 \end{equation}
The upper left block of \eqref{eq:2N-block} reads $-J C_{\Ji} - C_{\Ji} J^\top = B_eB_e^\top + \Delta B \Delta B^\top$.

\section{Proof of Proposition \protect\ref{prop:M_matrix}}
\label{sec:proof_prop_M_matrix}

We first state three properties of M-matrices that we use in the proof of Proposition~\ref{prop:M_matrix}. All of them are taken from \cite{berman1994nonnegative}. We next show how to build the matrix $\mathcal{D}$ of Proposition \ref{prop:M_matrix}.

\begin{proposition}\label{prop:Hpos}
 Let $\mathcal{H} = \alpha I - \mathcal{B}$ be an invertible M-matrix with $\mathcal{B} \geq 0$ and $\alpha > \rho(\mathcal{B})\geq 0$, where $\rho(\mathcal{B})$ is the spectral radius of $\mathcal{B}$. Then, $\mathcal{H}^{-1} \geq 0$.
\end{proposition}

\begin{proof}
 From $\rho\left( \frac{1}{\alpha}\mathcal{B} \right) <1$ and $\mathcal{B}\geq0$, it follows that $\mathcal{H}^{-1} = \frac{1}{\alpha} \left( I - \frac{1}{\alpha}\mathcal{B} \right)^{-1} = \frac{1}{\alpha}\sum_{k \geq 0} \frac{1}{\alpha^k} \mathcal{B}^k \geq 0$.
\end{proof}

\begin{proposition} \label{prop:positivity}
 Let $\mathcal{H}$ be an invertible M-matrix. Then, there is $\vec{x} > 0 $ such that $\mathcal{H}\vec{x} >0$.
\end{proposition}

\begin{proof}
 Let $\vec{x}_0 > 0$ be any vector. We obtain $\mathcal{H}^{-1} \geq 0$ from Proposition \ref{prop:Hpos}. Therefore, because $\mathcal{H}^{-1}\mathcal{H} = I$, it follows that the diagonal of $\mathcal{H}^{-1}$ must be positive. Set $\vec{x} = \mathcal{H}^{-1}\vec{x}_0$. Then $x_i \geq (\mathcal{H}^{-1})_{ii} (\vec{x}_0)_i > 0$ and $\mathcal{H}\vec{x} = \mathcal{H}\mathcal{H}^{-1}\vec{x}_0 = \vec{x}_0 > 0$.
\end{proof}

\begin{remark*}
The proof of Proposition \ref{prop:positivity} implies that we can choose any $\vec{x}_0>0$ such that we have $\mathcal{H}\vec{x} > 0$ for $\vec{x} = \mathcal{H}^{-1}\vec{x}_0$.
\end{remark*}

\begin{proposition} \label{prop:positivity_then_M_matrix}
 Let $\mathcal{H}$ be a symmetric Z-matrix (i.e., $\mathcal{H}_{ij}\leq 0$ for $i\neq j$). If there is $\vec{x} > 0 $ such that $\mathcal{H}\vec{x} >0$, then $\mathcal{H}$ is positive definite.
\end{proposition}

We now prove Proposition \ref{prop:M_matrix}.
By assumption, $\mathcal{H}$ and $\mathcal{H}^\top$ are M-matrices, and $\mathcal{H}\mathcal{D}+\mathcal{D}\mathcal{H}^\top $ is a symmetric Z-matrix for any diagonal matrix $\mathcal{D}$. 
We define $\vec{x} = \mathcal{H}^{-1}\vec{x}_0$ and $\vec{y} = (\mathcal{H}^\top)^{-1}\vec{y}_0$ for arbitrary $\vec{x}_0>0$ and $\vec{y}_0>0$.
Then, Proposition \ref{prop:positivity} implies that $\vec{x}>0$ and $\vec{y} > 0$. Using
$\vec{x}$ and $\vec{y}$, we define $\mathcal{D} = \diag\{x_1/y_1, \ldots, x_N/y_N\}$. Because $\mathcal{D}$ has positive diagonal entries, we obtain
 \begin{align*} (\mathcal{H}\mathcal{D}+\mathcal{D}\mathcal{H}^\top)\vec{y} & = \mathcal{H}\vec{x} + \mathcal{D} \mathcal{H}^\top \vec{y}\\
 & = \vec{x_0} + \mathcal{D}\vec{y}_0 \\
 & >0 \, ,
 \end{align*}
 which implies that $\mathcal{H}\mathcal{D} + \mathcal{D} \mathcal{H}^\top$ is positive definite by Proposition \ref{prop:positivity_then_M_matrix}.

\begin{remark*}
 If $\mathcal{H}$ is an M-matrix, $\vec{x}_0 = \mathcal{H}\vec{1}>0$, and $\vec{y}_0 = \mathcal{H^\top}\vec{1} >0$, then, for $\vec{x} = \mathcal{H}^{-1}\vec{x}_0 = \vec{1}$ and $\vec{y} = \mathcal{H^\top}^{-1}\vec{y}_0 = \vec{1}$, we obtain $\mathcal{D} = \diag\{x_1/y_1, \ldots, x_N/y_N\} = I$
and that $\mathcal{H}\mathcal{D}+\mathcal{D}\mathcal{H}^\top$ is positive definite. In particular, if $J$ is a Jacobian satisfying {\bf (A2), (A3)}, $J\vec{1} <0$, and $J^\top \vec{1}<0$, then $\mathcal{H}\mathcal{D}+\mathcal{D}\mathcal{H}^\top$ is positive definite, where
$\mathcal{H} = -J$. Therefore, 
$-J$ is an invertible M-matrix, and we can choose $\tilde{C}_{\textnormal{inj}} = I$ as $\mathcal{D}$ so that $\mathcal{H}\mathcal{D}+\mathcal{D}\mathcal{H}^\top = -J - J^\top$ is positive definite.
\end{remark*}

\section{Dynamical systems on networks in which $-J$ can be an M-matrix}
\label{sec:examples_for_M_matrix}

Dynamical systems on networks of the form \eqref{eqn:mu_i} have widely been used; see Section~\ref{sec:exact_injection} for applications.
Examples of dynamics on networks that satisfy assumption {\bf (A3)} include the birth and death process (BDP) models \cite{novozhilov2006biological}, gene-regulatory dynamics obeying Michaelis-Menten (MM) dynamics \cite{karlebach2008modelling, gao2016universal}, susceptible-infectious-susceptible (SIS) model \cite{pastor2001epidemic}, and mutualistic interaction (MI) dynamics on networks \cite{harush2017dynamic, gao2016universal}. We show the equations of these models in Table \ref{tab:examples_models}. For example, if the disease-free equilibrium of the SIS model, $\vec{X} = \vec{0}$, is asymptotically stable, then the off-diagonal entries of the Jacobian $J$ at the disease-free equilibrium are $J_{ij} = R \geq 0$. Therefore, $J$ satisfies {\bf (A2)} and {\bf (A3)}, and $-J$ is an M-matrix.

\begin{table}[t]
 \centering
 \caption{Examples of systems of the form $\mathrm{d}X_i = \left( F(X_i) + \sum_{j=1}^N a_{ij}G(X_i, X_j) \right) \mathrm{d}t$ with $G_2(X_i, X_j) \geq 0$.}
 \begin{tabular}{ccc}
Model & $\mathrm{d}X_i/\mathrm{d}t$ & $G(X_i,X_j)$ \\
 \hline \hline
 BDP & $-B X_i^b + R \sum_{j=1}^N a_{ij} X_j^a $ & $RX_j^a$ \\
 MM & $-B X_i^a + R \sum_{j=1}^N a_{ij} \frac{X_j^h}{1+X_j^h} $ & $R\frac{X_j^h}{1+X_j^h} $ \\
 SIS & $-BX_i +R \sum_{j=1}^N a_{ij}(1-X_i)X_j$ & $R(1-X_i)X_j$ \\
 MI & $-B X_i(1-X_i) + R \sum_{j=1}^N a_{ij} X_i \frac{X_j^b}{1+X_j^b} $ & $RX_i\frac{X_j^b}{1+X_j^b} $ \\
 \hline \hline
 \end{tabular}
 \label{tab:examples_models}
\end{table}

\section{Networks}
\label{sec:appendix_networks}

We use three network models and two empirical networks, all of which are connected. We generate a single instance of each network model and use it throughout the paper. First, we generate a random regular graph (RRG) with $N=30$ nodes and degree $k=9$, so that every node has degree $k$. Second, we generate a network with $N=30$ nodes and a heterogeneous degree distribution with mean degree $9$ and power-law exponent $2.5$ using the Goh--Kahng--Kim (GKK) model \cite{goh2001universal}. Third, we generate a network with $N=30$ nodes using the Lancichinetti--Fortunato--Radicchi (LFR) model \cite{lancichinetti2008benchmark}, which also produces a heterogeneous degree distribution. We set the mean degree to $9$, the maximum degree to $12$, and the mixing parameter to $\mu=0.1$, corresponding to a target fraction of 10\% of each node's edges connecting to nodes in other communities. The minimum and maximum community sizes are $10$ and $20$, respectively. We generate the RRG, GKK, and LFR networks using the functions \texttt{sample\_k\_regular}, \texttt{sample\_fitness\_pl}, and \texttt{sample\_lfr}, respectively, in the R package igraph (version 2.0.3).

We also use two empirical networks. The macaque cortical connectivity network (Macaque) \cite{honey2007network} has $N=47$ nodes and $313$ edges in the undirected version used here, whereas the original network has $505$ directed edges. Nodes of this network represent cortical regions. Edges represent anatomical pathways connecting pairs of cortical regions. We obtained the directed network from the Netzschleuder network repository \cite{peixoto2020netzschleuder} (entry \texttt{macaque\_neural}, network \texttt{cocomac47}). We symmetrized the directed network by placing an undirected edge between two regions if and only if a directed edge between them exists. The Chesapeake Bay trophic network (Chesapeake) \cite{baird1989seasonal} has $N=39$ nodes and $170$ edges. Nodes represent trophic groups. Undirected edges represent carbon exchange between them.

\section{Proof of  $-1 \le b/s_{\textnormal{c}}^2 \le N-1$}
\label{sec:b_sc}

The matrix $c^2I + b\,\vec{1}\vec{1}^\top$ has eigenvalue $c^2 + bN = (N-1)(s_{\textnormal{c}}^2+b)$ with the associated eigenvector $\vec{1}$ and eigenvalue $c^2 = s_{\textnormal{c}}^2(N-1-b/s_{\textnormal{c}}^2)$ with multiplicity $N-1$. The first eigenvalue is nonnegative if and only if $b/s_{\textnormal{c}}^2 \ge -1$. The second eigenvalue is nonnegative if and only if $b/s_{\textnormal{c}}^2 \le N-1$. Therefore, matrix $\Delta B\Delta B^\top =c^2I + b\vec{1}\vec{1}^\top$ is positive semidefinite if and only if $-1 \le b/s_{\textnormal{c}}^2 \le N-1$. 

\section*{Data and code availability}

The code that produces the numerical results is available at \url{https://github.com/esteban-vargasbernal/ews-noise-injection}.

\section*{Acknowledgements}

N.M.\,acknowledges support from the Japan Science and Technology Agency (JST) Moonshot R\&D Grant Number JPMJMS2021, the National Science Foundation (under grant no.\,2204936), and JSPS KAKENHI (under grant nos.\,JP 23H03414, 24K14840, and 24K03013).
The authors used Claude Opus 5.0 to assist with coding and used University of Michigan ChatGPT-6.1 Sol for language editing. The authors manually verified all code and manuscript text.

\bibliography{biblio}
\bibliographystyle{plain}

\end{document}